\documentclass[aps,prl,twocolumn,floatfix,superscriptaddress,10pt]{revtex4-2}

\usepackage{graphicx}
\usepackage{yfonts}
\usepackage{amsmath}
\usepackage{amssymb}
\usepackage{soul,color}
\usepackage{mathrsfs}
\usepackage[colorlinks=true,allcolors=blue]{hyperref}
\usepackage{ragged2e}
\usepackage{xcolor}

\usepackage{enumitem}

\DeclareFontFamily{U}{mathx}{}
\DeclareFontShape{U}{mathx}{m}{n}{<-> mathx10}{}
\DeclareSymbolFont{mathx}{U}{mathx}{m}{n}
\DeclareFontSubstitution{U}{mathx}{m}{n}
\DeclareMathAccent{\widecheck}{0}{mathx}{"71}

\begin{document}

\title{Taxonomy of memory circuit elements and their topological invariants}

\author{Nathan Astin}
\email{nastin@email.sc.edu}
\affiliation{Department of Physics and Astronomy, University of South Carolina, Columbia,
South Carolina 29208, USA}
\author{Massimiliano Di Ventra}
\email{diventra@physics.ucsd.edu}
\affiliation{Department of Physics, University of California, San Diego, La Jolla, CA 92093,
USA}
\affiliation{Center for Memory and Recording Research, University of California, San Diego, La Jolla, CA, 92093, USA}
\author{Yuriy V. Pershin}
\email{pershin@physics.sc.edu}
\affiliation{Department of Physics and Astronomy, University of South Carolina, Columbia,
South Carolina 29208, USA}

\begin{abstract} 
    Hysteresis curves of memory circuit elements exhibit topological features that reflect their underlying dynamics. Here, we introduce a symbolic code for classifying these curves through winding numbers, crossings, physics-protected and ordinary self-tangencies, and additional structural features. This framework accommodates both regular and irregular curves, extending beyond the restrictions of the Whitney-Arnold classification. Application of this taxonomy to theoretical and experimental hysteresis curves demonstrates its ability to characterize diverse structures and provides a rigorous basis for studying their robustness to noise and parameter variations.
\end{abstract}


\maketitle




In recent years a lot of attention has been given to the theory and application of memory circuit elements (memelements for short)~\cite{diventra09a}, such as memristive, memcapacitive and meminductive elements---namely resistors, capacitors, and inductors with memory, respectively. These systems showcase a wide range of hysteresis curves in their input-output 
variables when subject to a periodic drive, and the properties of such hysteresis curves have been the subject of some studies (see, e.g.,~\cite{Pershin01042011,Biolek12a,biolek20a,lipan2026}). 

Memristive elements (the most extensively studied class) typically display  ``figure-eight'' current–voltage curves passing through the origin. These curves fall into two topologically distinct classes: non-self-crossing and self-crossing~\cite{Pershin01042011}. In non-self-crossing (pinched) curves, the ascending and descending branches touch at the origin, as in unipolar devices such as thermistors. In self-crossing curves, the branches intersect, forming a twisted figure eight characteristic of bipolar devices~\cite{Pershin01042011}.
These types of hysteresis curves are just a subset of more complex loop geometries that have been observed experimentally 
or explored theoretically. However, no comprehensive and general understanding of such curves has been provided so far. Since the 
topological aspects of such curves can directly affect their invariance under different experimental conditions it would then be important to provide a unified classification of such curves and identify their topological invariants with the goal to gain insight into their robustness against noise and parameter variations. In this Letter 
we indeed provide such a taxonomy of memelements and analyze the topological properties of their hysteretic input-output curves.

{\it General memelement dynamics---}Memory circuit elements are commonly described by a system of algebraic-differential equations of the form~\cite{diventra09a}
\begin{align}
Y(t) &= g(\mathbf{x}, U)\, U(t), \label{eq:01} \\
\frac{\mathrm{d}\mathbf{x}}{\mathrm{d}t} &= \mathbf{f}(\mathbf{x}, U). \label{eq:02}
\end{align}
Here, $U$ and $Y$ are the input and output circuit variables, respectively; the function $g(\mathbf{x}, U)$ represents a generalized response,  and $\mathbf{x}$ is an $n$-vector of internal state variables whose temporal evolution is determined by the vector function $\mathbf{f}(\cdot)$. In particular, if $U$ is the current and $Y$ is the voltage, then $g$ corresponds to the memristance; if $U$ is the voltage and $Y$ is the charge, then $g$ corresponds to the memcapacitance; and if $U$ is the current and $Y$ is the magnetic flux, then $g$ corresponds to the meminductance. 


\begin{figure}[b]
    \begin{centering}
    \includegraphics[width=0.93\linewidth]{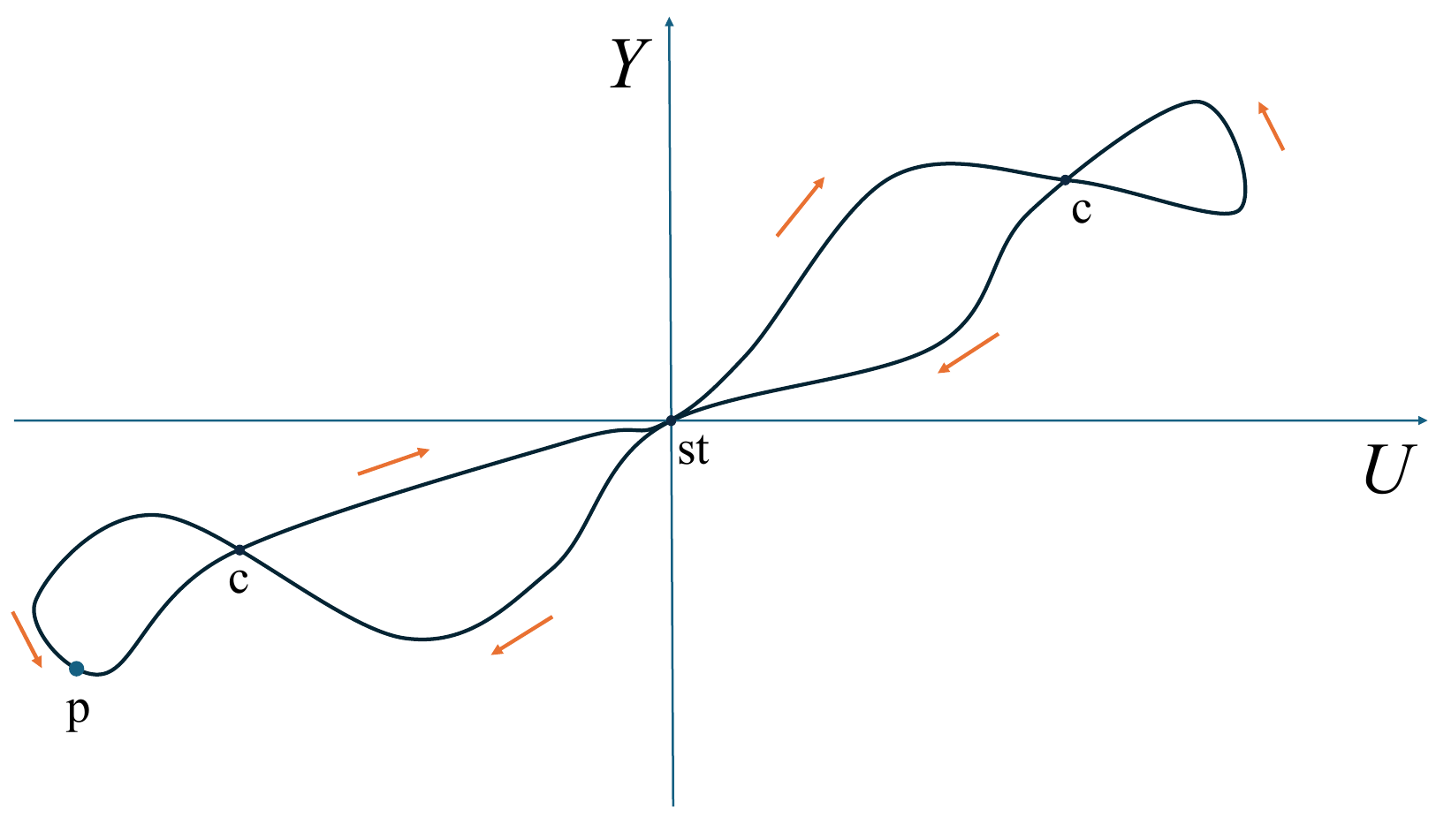}
    \end{centering}
    \caption{A hypothetical $Y$--$U$ hysteresis curve of a memory circuit element with two crossing points (c) and one self-tangent point (st). The arrows indicate the direction of traversal along the curve. As explained in the text this has a symbolic code of $\overleftarrow{\textnormal{O}}\times\overrightarrow{\textnormal{O}}\widecheck{\asymp}\overrightarrow{\textnormal{O}}\times\overleftarrow{\textnormal{O}}$.}    
    \label{fig:1}
\end{figure}

\begin{figure*}[t]

    \begin{minipage}[b]{11.5cm}
        \centering
        \begin{minipage}[b]{5.5cm}
            \centering
           (a)\includegraphics[width=5.0cm]{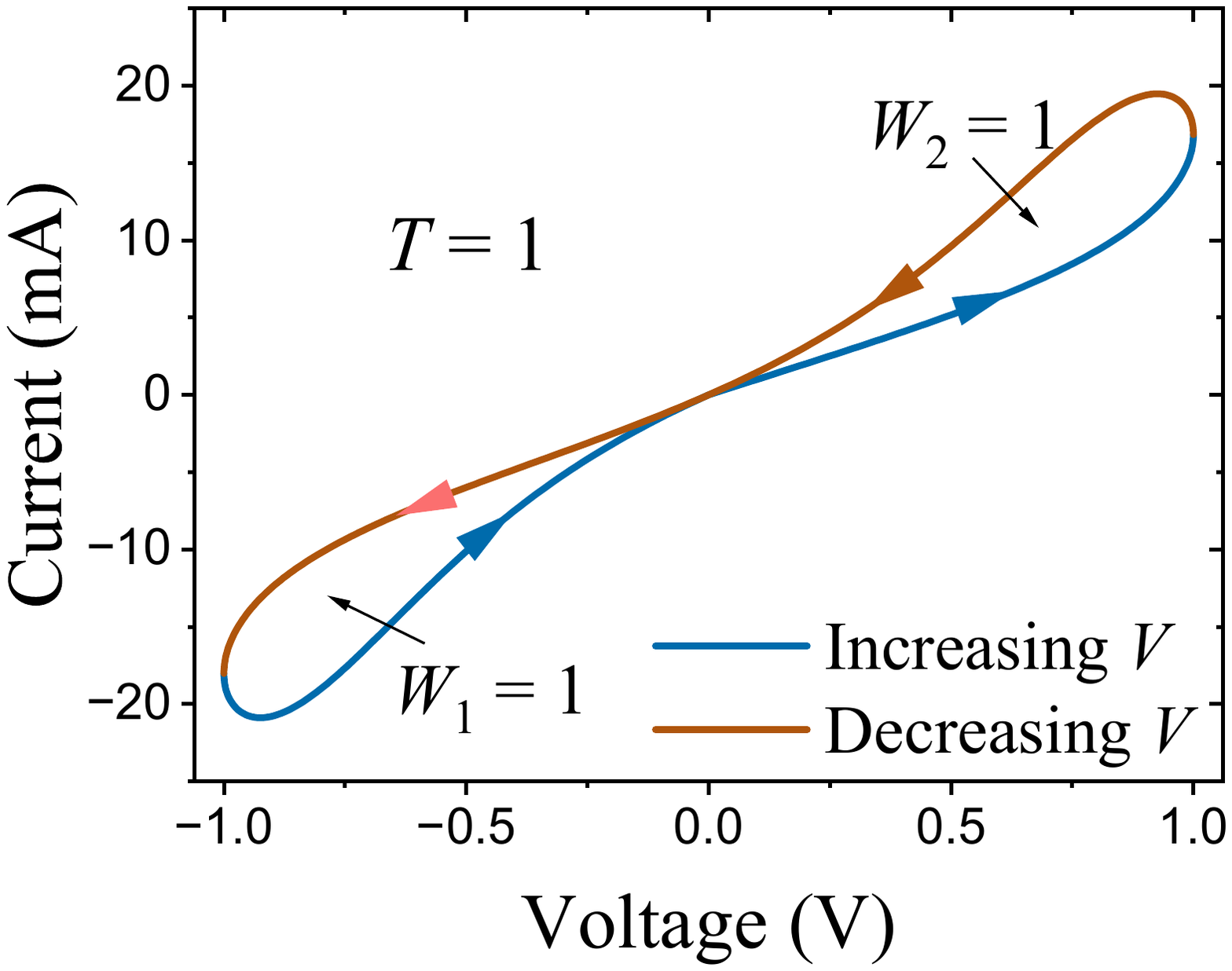}
        \end{minipage}
        \begin{minipage}[b]{5.5cm}
            \centering
            (b)\includegraphics[width=5.0cm]{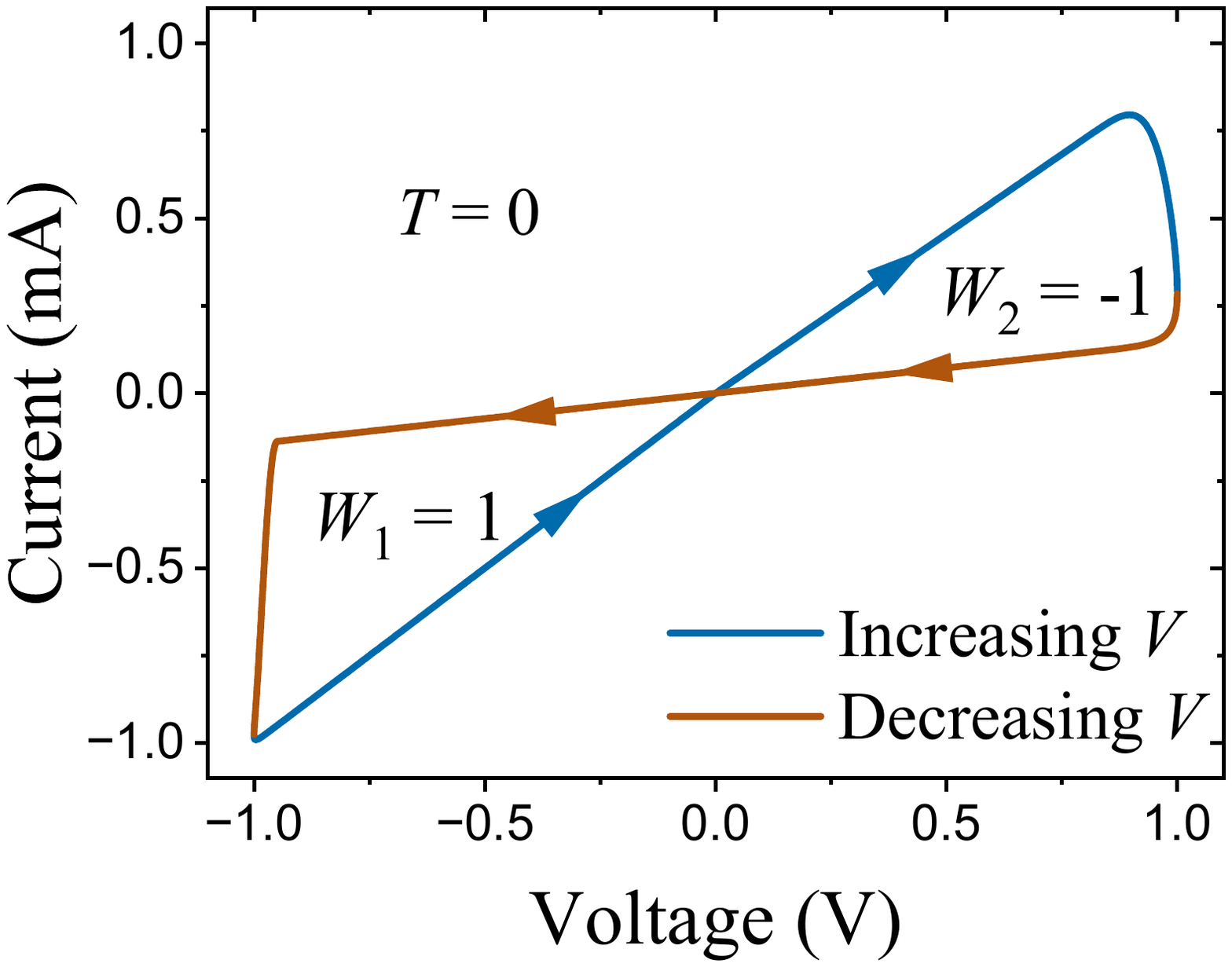}
        \end{minipage}
        
        
        \begin{minipage}[b]{5.5cm}
            \centering
           (c)\includegraphics[width=5.0cm]{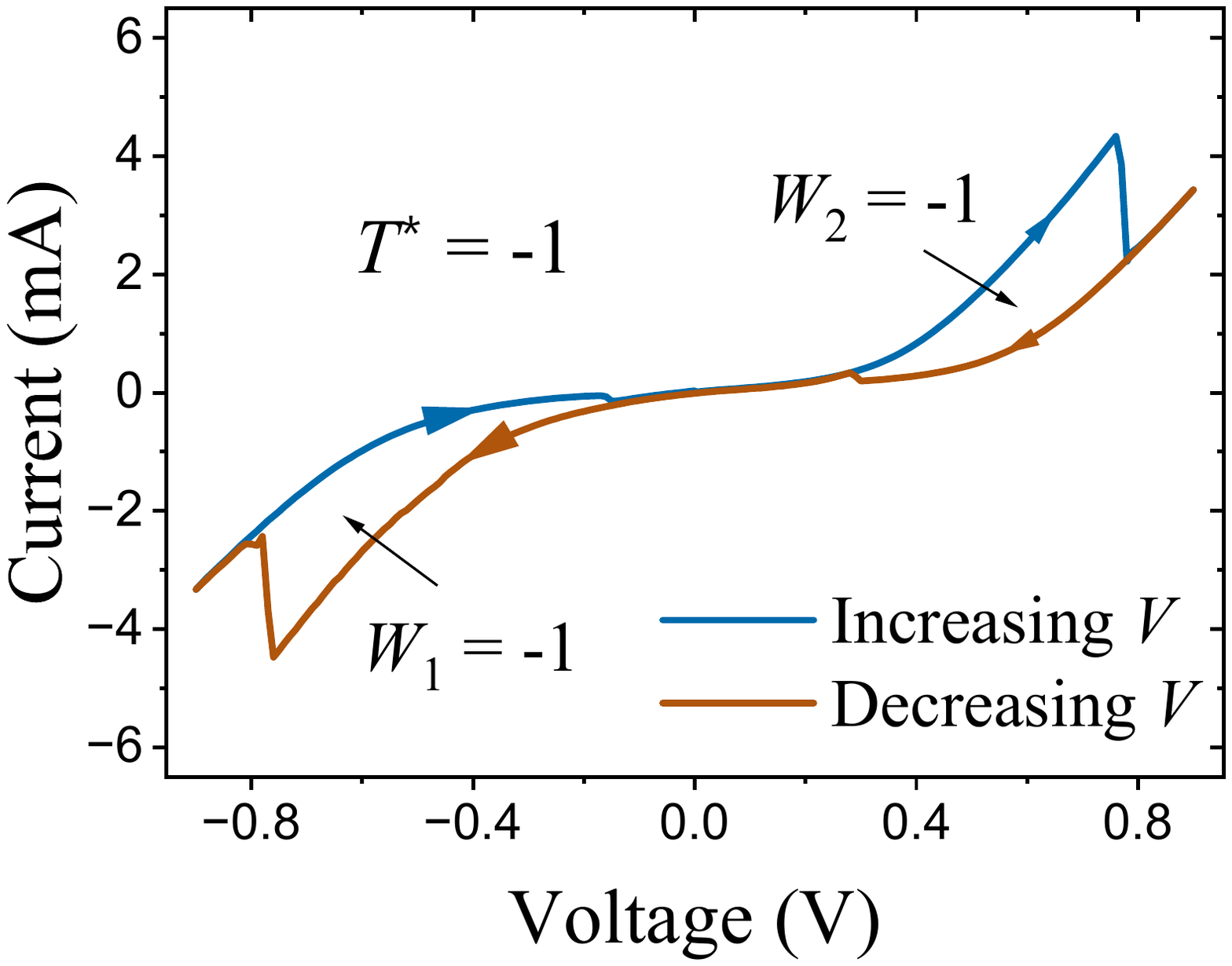}
        \end{minipage}
        \begin{minipage}[b]{5.5cm}
            \centering
            (d)\includegraphics[width=5.0cm]{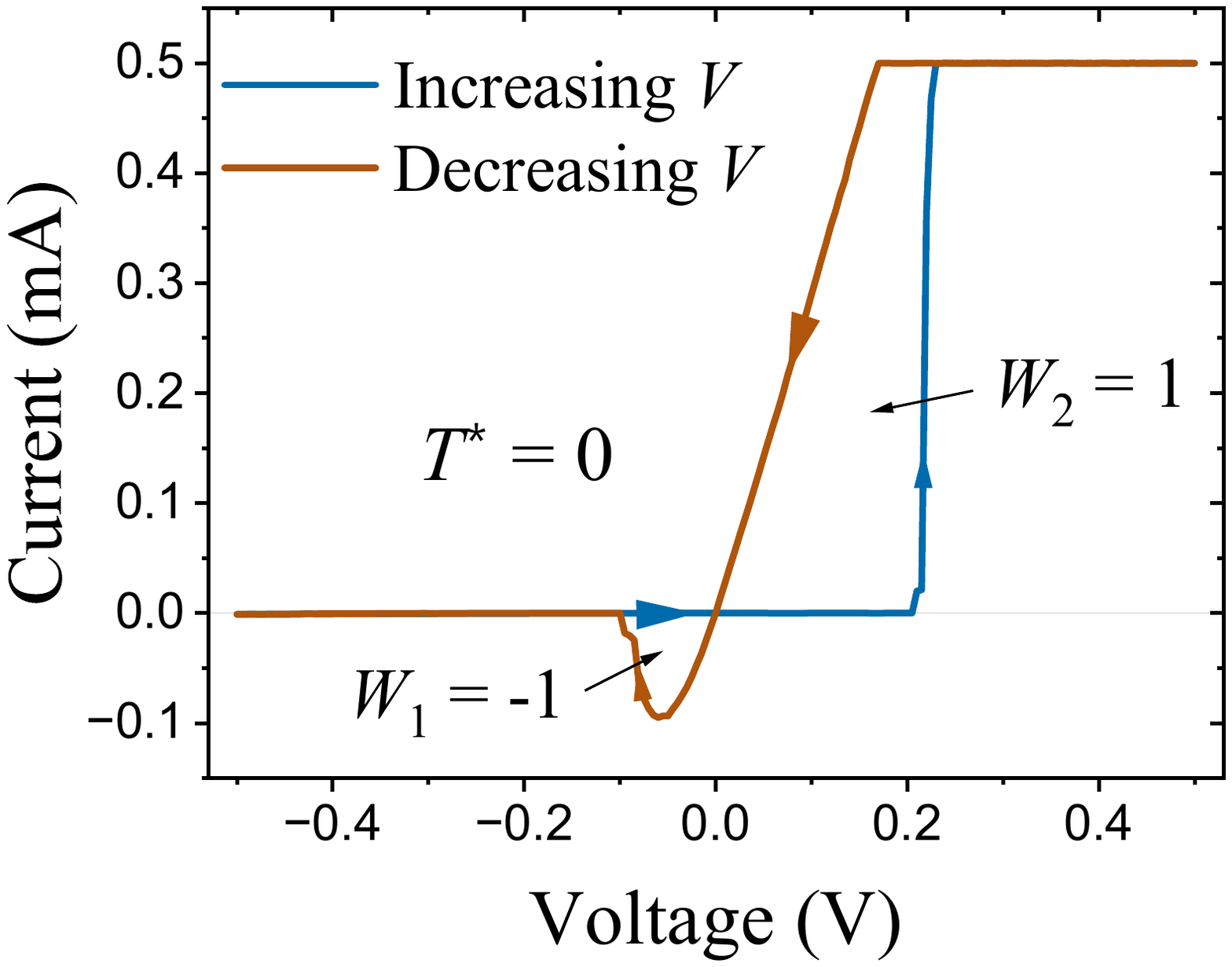}
        \end{minipage}
    \end{minipage}
        \centering
    \begin{minipage}[b]{5.5cm}
        \centering
       (e)\includegraphics[width=5cm]{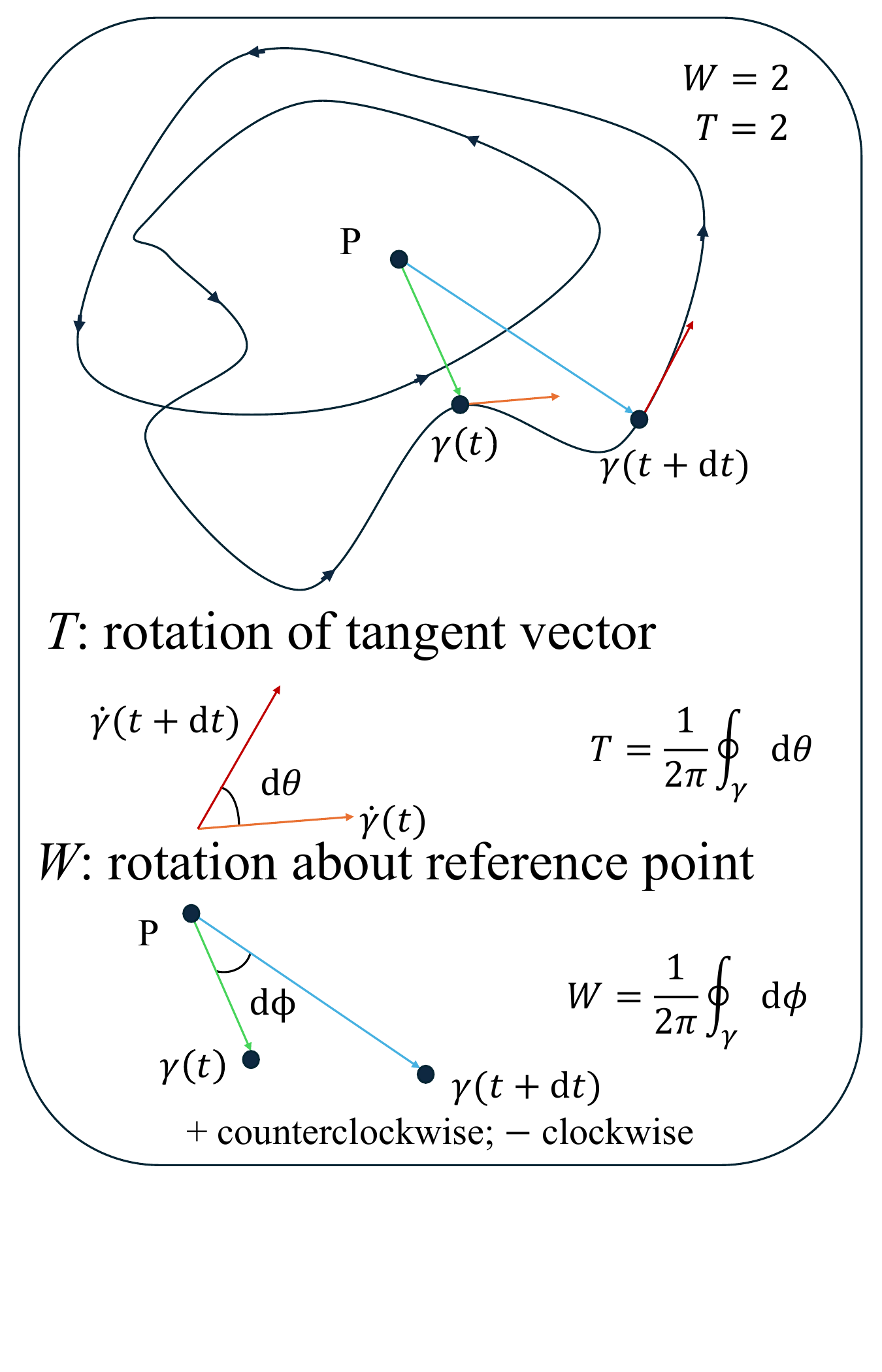}
    \end{minipage}
\caption{(a)-(d) Examples of figure-eight-shaped curves representing different topological cases: (a)
a non-self-crossing curve ($\overleftarrow{\textnormal{O}}\widecheck{\asymp}\overleftarrow{\textnormal{O}}$) with $T=+1$, generated using a thermistor model outlined in \cite{Pershin01042011}; (b) a self-crossing curve ($\overleftarrow{\textnormal{O}}\widecheck{\times}\overrightarrow{\textnormal{O}}$) with $T=0$, generated using a threshold-type model~ \cite{Kvatinsky2013};
(c) a non-self-crossing curve ($-\overrightarrow{\textnormal{O}}\widecheck{-}\overrightarrow{\textnormal{O}}-$) with $T^*=-1$, experimentally observed in an EGaIn memristive device~\cite{pershin2026egain}~heated to 45~$^\circ\text{C}$;  and (d) a self-crossing curve ($-\overrightarrow{\textnormal{O}}\widecheck{\times}\overleftarrow{\textnormal{O}}-$) with $T^*=0$, experimentally observed in a Cr Knowm memristor. $T^*$ is defined by Eq.~(\ref{eq:T4}).  (e) Geometrical meaning of the rotation and winding numbers. See Appendix A for the theoretical models and parameters used to generate curves (a) and (b).}    \label{fig:2}
\end{figure*}

Under periodic driving, memory circuit elements generally exhibit same-period responses that form hysteretic input–output curves. A hypothetical hysteresis curve is shown in Fig.~\ref{fig:1}, which showcases two crossing points (labeled by ``c'') and one self-tangent point (labeled by ``st''). Generally, in the case of memristive systems, the curve is located in the first and third quadrants. In memcapacitive and meminductive systems, however, the curve can span all four quadrants, as illustrated in one of the examples below.
As already mentioned, a wide variety of curve structures have been experimentally observed or predicted theoretically~\cite{Pershin01042011}. Our next goal is then to provide a general
classification of these structures.

{\it Taxonomy of hysteresis curves---} We start by introducing a concise symbolic code to represent hysteresis curves. 
For this purpose, we first discuss essential features of theoretical and experimental hysteresis curves that will serve as the basis for their classification. Fig.~\ref{fig:2} shows examples of figure-eight curves obtained numerically and experimentally. In addition to self-tangency (Figs.~\ref{fig:2}(a) and (c)) or crossing (Figs.~\ref{fig:2}(b) and (d)) at the origin, these curves exhibit other notable features. In particular, the curve for the EGaIn memristive device~\cite{pershin2026egain} (Fig.~\ref{fig:2}(c)) contains overlapping segments in the central region, approximately from $-0.15$~V to $0.3$~V, and at its left and right boundaries. The central overlap can be viewed as an extended self-tangency, whereas the boundary overlaps correspond to cusps. In some other devices, the tangent direction at a boundary changes abruptly by an angle different from $\pm\pi$; we refer to such points as corners.

Based on these observations, we adopt the following symbolic code to characterize hysteresis curves:
\begin{align*}
        \times&=\textnormal{crossing,}\\\textnormal{O}&=\textnormal{loop,} \\ \asymp &=\textnormal{point of self-tangency,}\\
        -&=\textnormal{overlap or cusp,} \\ 
        \textnormal{$<$O, O$>$}&=\textnormal{loop with left/right corner,}\\
        \widecheck{} \;\; &=\textnormal{accent on central element (at $U=0$),}\\
        \xrightarrow{},\xleftarrow{}&= \textnormal{winding direction of a loop $(-1,1)$.}
\end{align*} 

 As an example, the hysteresis curves in Fig.~\ref{fig:1} and~\ref{fig:2}(c) can be represented by $$\overleftarrow{\textnormal{O}}\times\overrightarrow{\textnormal{O}}\widecheck{\asymp}\overrightarrow{\textnormal{O}}\times\overleftarrow{\textnormal{O}} \;\;\; \textnormal{and} \;\;\; -\overrightarrow{\textnormal{O}}\widecheck{-}\overrightarrow{\textnormal{O}}-,$$ respectively.
Importantly, this taxonomy preserves the ordering and structure of crossings, loops, and self-tangencies within each hysteresis curve, thereby providing a more detailed description that bridges the gap between theoretical models and experimental devices.

\setlist[itemize]{nosep}

The symbolic code obeys the following rules:
\begin{itemize}
\item Crossings join loops with opposite winding directions: $\overleftarrow{\textnormal{O}}\times\overleftarrow{\textnormal{O}}$ and $\overrightarrow{\textnormal{O}}\times\overrightarrow{\textnormal{O}}$  are forbidden.
\item Self-tangencies join loops with the same winding direction: $\overleftarrow{\textnormal{O}}\asymp\overrightarrow{\textnormal{O}}$ and $\overrightarrow{\textnormal{O}}\asymp\overleftarrow{\textnormal{O}}$ are forbidden.
\item When a self-tangency transforms into two crossings, $\asymp$ becomes $\times\overrightarrow{\textnormal{O}}\times$ or $\times\overleftarrow{\textnormal{O}}\times$, depending on the neighboring loops' winding directions.
\item A self-tangency located at the origin $\widecheck{\asymp}$ typically represents a physics-protected self-tangency.
\item The first and last symbols in the code for a regular curve~\footnote{A parametric curve, $\gamma(t)$, is considered regular if there exists no singular points, such that $\dot{\gamma}(t_c)\neq(0,0)$ for any $t_c$. Within the symbolic code framework, a necessary condition for curve regularity is that the code begins and ends with loops: $\textnormal{O}....\textnormal{O}$.} are both $\textnormal{O}$.
\end{itemize}




In principle, the symbolic code can be further expanded by including other features or singularities, such as jumps and internal corners. Examples of, e.g., internal corners, can be clearly recognized in Fig.~\ref{fig:2}(c) and (d).

\begin{figure}[t]
    \centering
    (a)
    \includegraphics[width=0.93\linewidth]{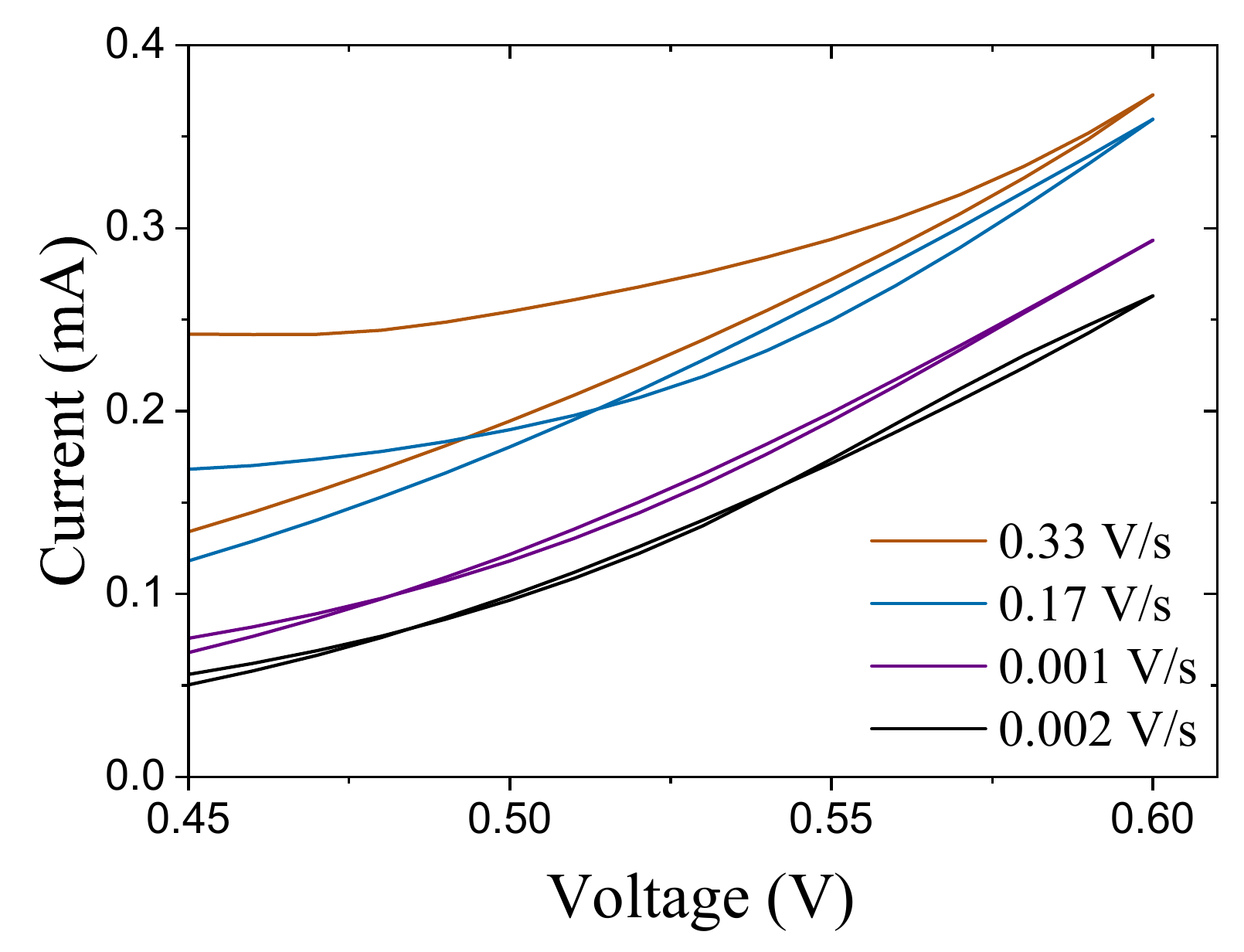}\\
    (b) 
    \includegraphics[width=0.93\linewidth]{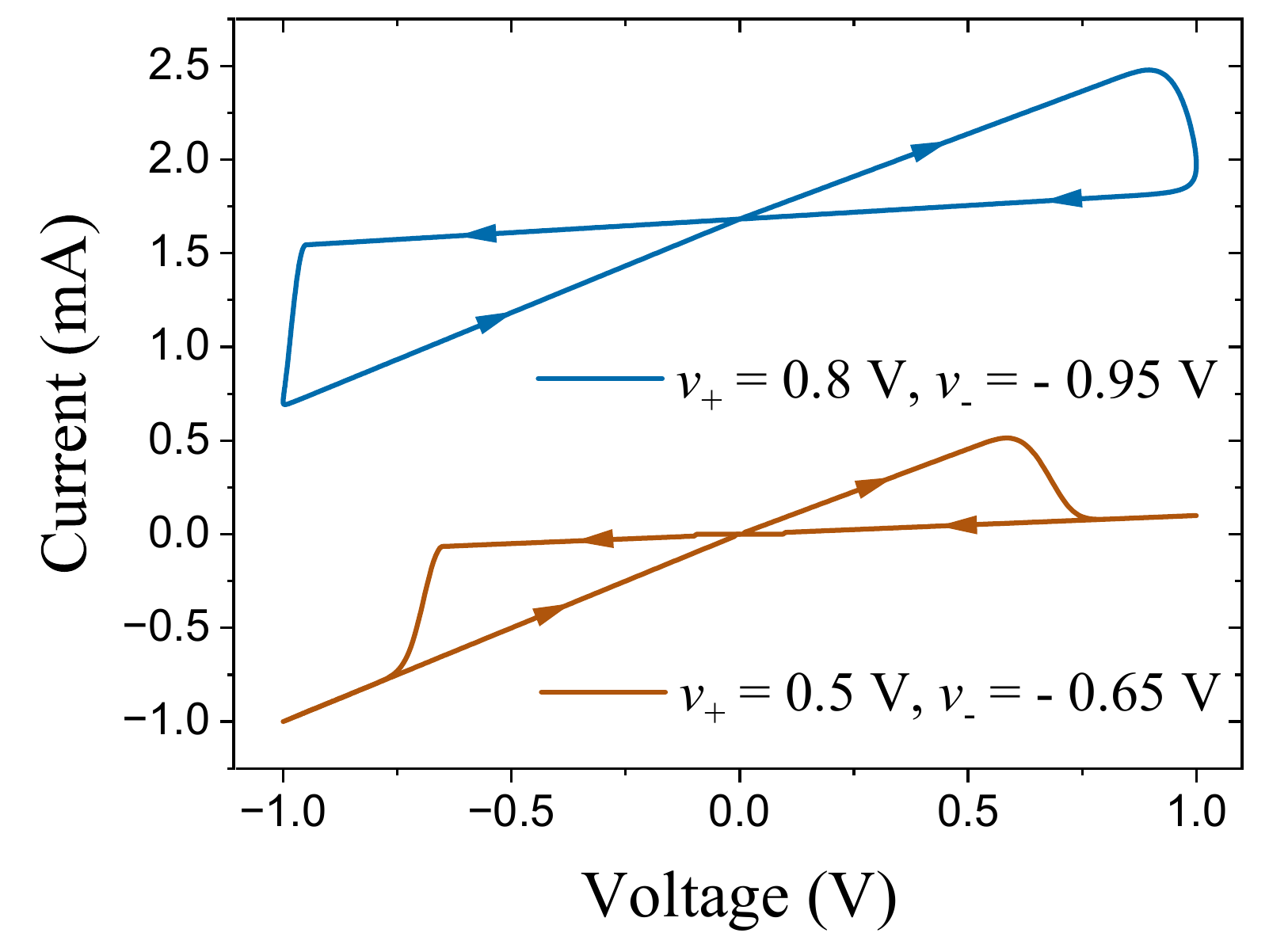}
    \caption{ Examples of deformations that (a) introduce crossings through a cusp in an experimental EGaIn memristive device~\cite{pershin2026egain} due to changing voltage driving frequency, and (b) introduce cusps into a regular hysteresis curve of a threshold-type model~\cite{Kvatinsky2013} by changing the voltage threshold values. See Appendix A for more details. For curves in (b), the symbolic code is $\overleftarrow{\textnormal{O}}\widecheck{\times}\overrightarrow{\textnormal{O}}$ (top curve) and $-\overleftarrow{\textnormal{O}}\widecheck{\times}\overrightarrow{\textnormal{O}}-$ (bottom curve). }
    \label{fig:5}
\end{figure}

{\it Deformations of hysteresis curves---}Let us now briefly discuss the deformations of hysteresis curves. 
Physically allowable deformations are restricted to changes in hysteresis curves arising from variations in the input parameters associated with Eqs.~(\ref{eq:01}) and~(\ref{eq:02}), such as the input waveform, amplitude, or frequency. These variations can introduce or remove topological features, such as singular points or crossings, as illustrated in Fig.~\ref{fig:5}. 

Importantly, at sufficiently high frequencies, the device memory cannot follow the input signal, and the response is expected to become purely nonlinear and non-hysteretic~\cite{diventra09a}. This implies that for any device one can find a physically allowable deformation such that its final hysteresis curve is irregular.

In the following, we consider the relation of our code to (i) Whitney-Graustein theorem, and (ii) Arnold invariants. Specifically, we will show that the invariant features related to (i) and (ii) can be easily extracted from our symbolic code.

{\it Relation to Whitney-Graustein theorem---}First, we consider regular curves and deformations that preserve regularity. In this setting, the Whitney--Graustein theorem~\cite{Whitney1937} states that two smooth, regular closed plane curves can be continuously deformed into one another through regular curves \textcolor{black}{(immersions)} if and only if they have the same rotation (turning) number. For a normal curve~\footnote{A ``normal curve'' is one that has no singularities other than a finite number of simple crossing points. Any curve may be made normal by an arbitrarily
small deformation~\cite{Whitney1937}} with an outside starting point (selected on an arc immediately adjacent to the outside region), in the terminology of Whitney~\cite{Whitney1937}, the rotation number is related to its simple crossing points by
\begin{equation}
T=\mu+N^+-N^-, \label{eq:T3}
\end{equation}
where \(\mu=1\) (\(-1\)) is the winding number of the inner region immediately adjacent to the starting point, and \(N^+\) (\(N^-\)) denotes the number of positive (negative) crossings~\footnote{A crossing is positive (negative) if the tangent direction of the branch encountered second is obtained from that of the branch encountered first by a clockwise (counterclockwise) rotation.}. Figure~\ref{fig:2}(e) illustrates the meaning of both the winding and rotation numbers, while their mathematical expressions are provided in Appendix B. \hl{}

For regular hysteresis curves, the rotation number can be easily extracted from the symbolic code. In fact, one realizes that the rotation number in Eq.~(\ref{eq:T3}) can be computed alternatively as a sum of the winding numbers for effective loops (separated by crossing points or extended crossings). Consider the example in Fig.~\ref{fig:1}, represented by $\overleftarrow{\textnormal{O}}\times\overrightarrow{\textnormal{O}}\widecheck{\asymp}\overrightarrow{\textnormal{O}}\times\overleftarrow{\textnormal{O}}$. As the winding numbers for the effective loops are $\{1,-1,1\}$, the rotation number is $T=1$.

\begin{figure}
\centering
    \includegraphics[width=\linewidth]{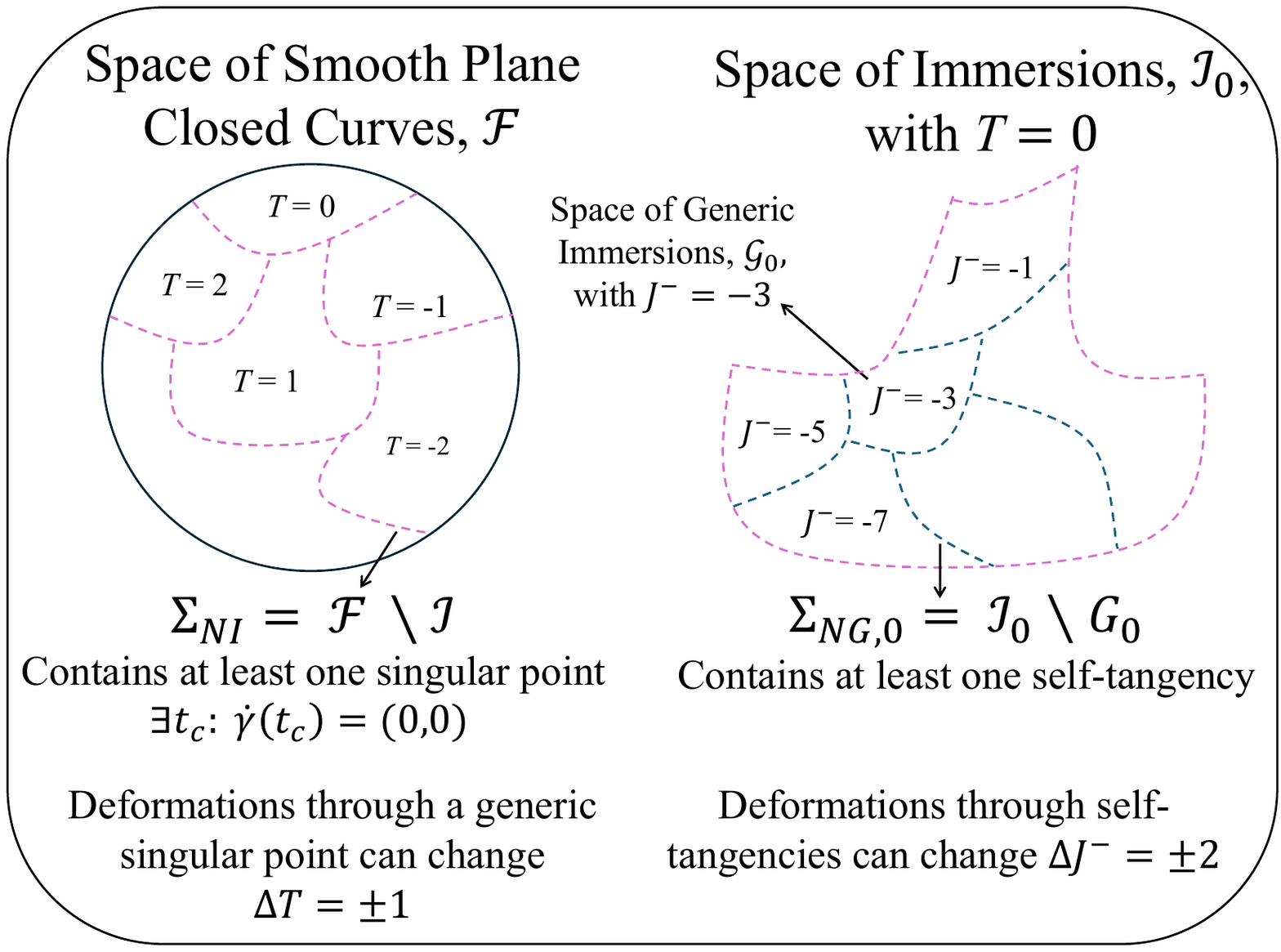}
    \caption{ Schematic representation of (left) the space of smooth closed plane curves, $\mathcal{F}$, and (right) the space of immersions, $\mathcal{I}_0$, with $T=0$. The dashed lines represent discriminant subsets separating regions with different $T$ and $J^-$ values, rather than individual transformations. For the considered driving procedure, only inverse self-tangencies are relevant to the discriminant separating regions with different $J^-$ values. }   
    \label{fig:3}
\end{figure}

\begin{figure}[t]
    \centering
    \includegraphics[width=0.93\linewidth]{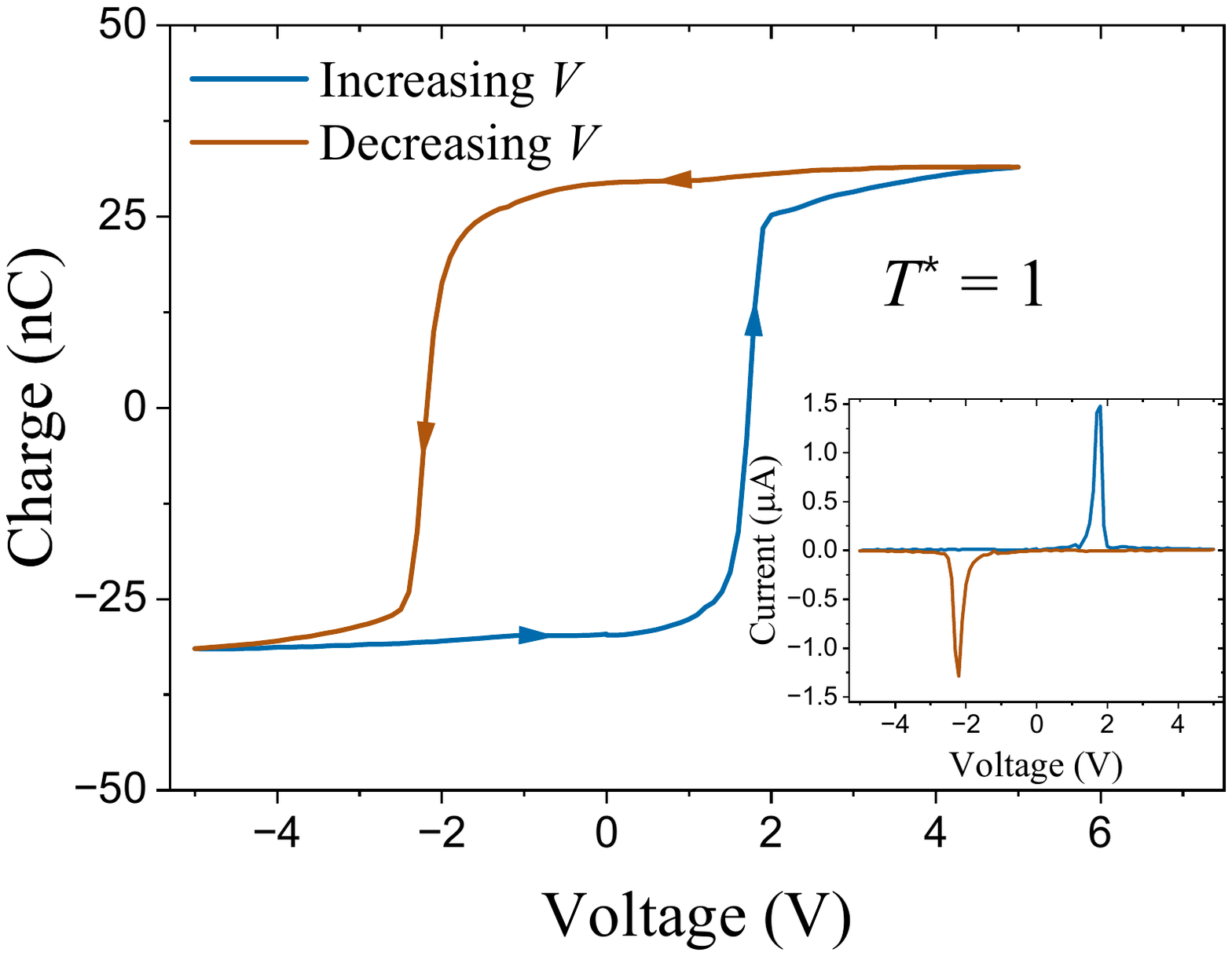}
    \caption{Experimentally measured charge-voltage ( $<\overleftarrow{\textnormal{O}}>$) and current-voltage (inset) curves of a ferroelectric memcapacitor (20/80 PZT capacitor of a thickness of 260 nm and $10^5$~\textmu{m}$^2$ area with platinum electrodes, Radiant Technologies, Inc.).
    Note the similarity with a multilayer memcapacitor of Ref.~\cite{Julian10a}, characterized by a regular $\overleftarrow{\textnormal{O}}$.
    }
    \label{fig:4}
\end{figure}

Additionally, to favor the comparison of regular and irregular hysteresis curves, we propose an effective rotation number for irregular curves, 
\begin{equation}\label{eq:T4}
    T^*=\sum\limits_iW_i,
\end{equation}
based on winding numbers of loops, $W_i$. Note that the alternation of effective winding numbers restricts the effective rotation number to $0$ or $\pm1$. Examples of $T^*$ are shown in Figs.~\ref{fig:2}(c)–(d) and~\ref{fig:4}. For regular curves, $T^*=T$ (the true rotation number).

Importantly, the effective winding numbers remain invariant under deformations that do not move the curve across the reference point (see Fig.~\ref{fig:2}(e)). We therefore consider the winding number associated with each individual loop, rather than a fixed reference point, as a suitable characteristic for irregular curves. This requires consistently identifying and tracking loops throughout a deformation, as new loops may emerge and existing ones disappear; see Appendix C for details.

{\it Relation to Arnold topological invariants---} Here we focus on regular curves.
The space of immersions can be further partitioned into generic immersions, $\mathcal{G}$, and its own discriminant, $\Sigma_{NG}$. Genericity requires curves' self-intersections to only consist of transverse double points (crossings). The Arnold invariants~\cite{arnold1994topological}, $J^+$, $J^-$, and
$St$---known as the direct jump, inverse jump, and strangeness invariants,
respectively---refine the Whitney classification~\cite{Whitney1937} \textcolor{black}{for generic} plane
curves. Their behavior under the three elementary deformation events, namely
direct and inverse self-tangencies and triple-point passages, is as follows.
A positive direct (inverse) self-tangency event changes $J^+$ ($J^-$) by
$+2$ ($-2$), while a positive triple-point passage changes $St$ by
$+1$. In each case, the other two invariants remain unchanged. Therefore, the nongeneric discriminant, $\Sigma_{NG}$, consists of the union of the spaces of immersed curves containing one or more triple points, direct self-tangencies, or inverse self-tangencies. As before, deformations that cross this nongeneric discriminant allow one or more of the Arnold invariants to change, depending on which component is crossed. This is illustrated in Fig.~\ref{fig:3} for both the nongeneric and nonimmersion discriminants. Specifying the invariants on the Arnold standard curves K$_i$~\cite{arnold1994plane} uniquely fixes their normalization ($St(K_0)=0$, $J^+(K_0)=0$, $J^-(K_0)=-1$, $St(K_i)=i-1$, $J^+(K_i)=-2(i-1)$, $J^-(K_i)=-3(i-1))$, $i \in \mathbb{N}_{>0}$). Here, K$_0$ is the figure-eight curve, and K$_i$ a curve with $i-1$ ordinary nodes of transversal self-intersections (or ``curls''). Moreover,  $J^+-J^-=N^++N^-\equiv N$, which is the total number of self-crossing points. 

Since the hysteresis curves are obtained by upward and downward sweeps of $U$, two values of $Y$ correspond to a given $U$. Consequently, the regular curves of memory circuit elements belong to either the K$_0$ or K$_1$  classes of Arnold~\cite{arnold1994topological}, and hence have $St=0$. Additionally, since the upward and downward branches have opposite orientations at each value of $U$, direct self-tangency events are excluded, implying that $J^+=0$ and $J^-=-N$.

Furthermore, while the Whitney invariant~\cite{Whitney1937} is robust with respect to the presence or absence of self-tangent points, like $\asymp$ in Fig.~\ref{fig:1}, in Arnold theory~\cite{arnold1994topological} self-tangencies play a special role representing transitions states at the discriminant. However, certain self-tangencies, $\mathfrak{s}$, are {\it physics-protected}, which can be considered fundamental, and as such can be excluded from the discriminant. An example of such self-tangencies can be seen in Fig.~\ref{fig:1} and Fig.~\ref{fig:2}(a), where a self-tangency at zero voltage is dictated by Ohm's law. At this specific location, the self-tangency can not be deformed into a pair of crossings. 
Therefore, in the context of Arnold's theory, it should be considered as a physics-protected static feature of the curve that does not place the curve on the discriminant.


As an example, let us consider again the curve in Fig.~\ref{fig:1}, represented by $\overleftarrow{\textnormal{O}}\times\overrightarrow{\textnormal{O}}\widecheck{\asymp}\overrightarrow{\textnormal{O}}\times\overleftarrow{\textnormal{O}}$.  It follows from the symbolic code and the discussion above that this curve belongs to the K$_1$ class of Arnold~\cite{arnold1994topological}, with $J^+=0$, $J^-=-2$, and $St=0$.

{\it Discussion---} Memory circuit elements represent a broad group of devices characterized by a variety of hysteresis curves. Some of the most common curves are presented in  Figs.~\ref{fig:2}(a)-(d),~\ref{fig:5}(a)-(b) and~\ref{fig:4} for representative memristive and memcapacitive devices, respectively. The topologies of their hysteresis curves are  defined by the physics of their memory. For example, as anticipated, the self-crossing and non-self-crossing (self-tangent) curves in Fig.~\ref{fig:2} are often associated with bipolar and unipolar switching mechanisms~\cite{Pershin01042011}, respectively.

Generally, the deformations induced by variations in the input parameters need not preserve curve regularity; therefore, no general invariants exist. Nevertheless, the symbolic code introduced in this Letter provides a sufficiently detailed characterization of hysteresis curves in certain regions of input parameters. As we demonstrated above, such a characterization extends far beyond the traditional theories to irregular curves, and capture several other features overlooked by Whitney-Arnold theory. 
For deformations preserving regularity, our symbolic code supplies the invariant values. Therefore, the symbolic code provides a different unified characterization approach for both regular and irregular curves. Using this code, we can then summarize the topological quantities for the examples considered in this work in Table~\ref{tab:1}. 

\begin{table}[t]
\caption{Topological quantities for the selected hysteresis curves presented in this Letter: effective rotation number $T^*$ (equivalent to the true rotation number for regular curves), Arnold class $K_i$ (defined for regular curves), negative crossing number $J^-$, ordered set of winding numbers $W$, and number of physics-protected self-tangencies $\mathfrak{s}$. }
\label{tab:1}
\begin{ruledtabular}
\begin{tabular}{cccccc}
Example & $T^*$ & Class & $J^-$ & W & $\mathfrak{s}$ \\
\hline
Fig.~\ref{fig:1} & 1 & K$_1$ & -2 & \{1,-1,1\} & 1 \\
Fig.~\ref{fig:2}(a) & 1 & K$_1$ & 0 & \{1\} & 1\\
Fig.~\ref{fig:2}(b) & 0 & K$_0$ & -1 & \{1,-1\}& 0 \\
Fig.~\ref{fig:2}(c) & -1 & undefined & 0 & \{-1\} & 1 \\
Fig.~\ref{fig:2}(d) & 0 & undefined & -1 & \{-1,1\} & 0 \\
Fig.~\ref{fig:5}(b,orange) &  0 & undefined & -1 & \{1,-1\} & 0 \\
Fig.~\ref{fig:4} & 1 & undefined & 0 & \{1\}  & 0 \\
\end{tabular}
\end{ruledtabular}
\end{table}

{\it Conclusions---}In this Letter, we introduced a symbolic code for classifying memelement hysteresis curves beyond the regularity and self-tangency restrictions of the Whitney-Arnold classification~\cite{Whitney1937,arnold1994topological}. The code captures winding numbers, physics-protected self-tangencies, and additional structural features of both regular and irregular curves. Winding numbers remain invariant under deformations that avoid a chosen reference point and define an effective rotation number, while physics-protected self-tangencies persist under physically allowable deformations. This framework can be extended to address noise and parameter sensitivity near critical configurations. By connecting hysteresis topology to intrinsic device dynamics, it may also identify signatures of memory beyond classical circuits, including non-Markovian quantum dynamics~\cite{salmilehto_quantum_2017,TapiaMaureira2026Memory}.

{\it Acknowledgments---}This work was supported by NSF grants No. ECCS-2229880 and EFRI-2318139. MD also acknowledges partial
support from the Center for Memory and Recording Research at the University of California, San Diego.

\appendix

\renewcommand{\theequation}{A\arabic{equation}}
\setcounter{equation}{0}
\renewcommand{\thefigure}{A\arabic{figure}}
\setcounter{figure}{0}

{\it Appendix A: Device models---}
In Fig.~\ref{fig:2}(a) and (b), two memristive devices are simulated: a thermistor and threshold-based adaptive memristor. 

\begin{figure}[t]
    \centering
    (a) \includegraphics[width=0.93\linewidth]{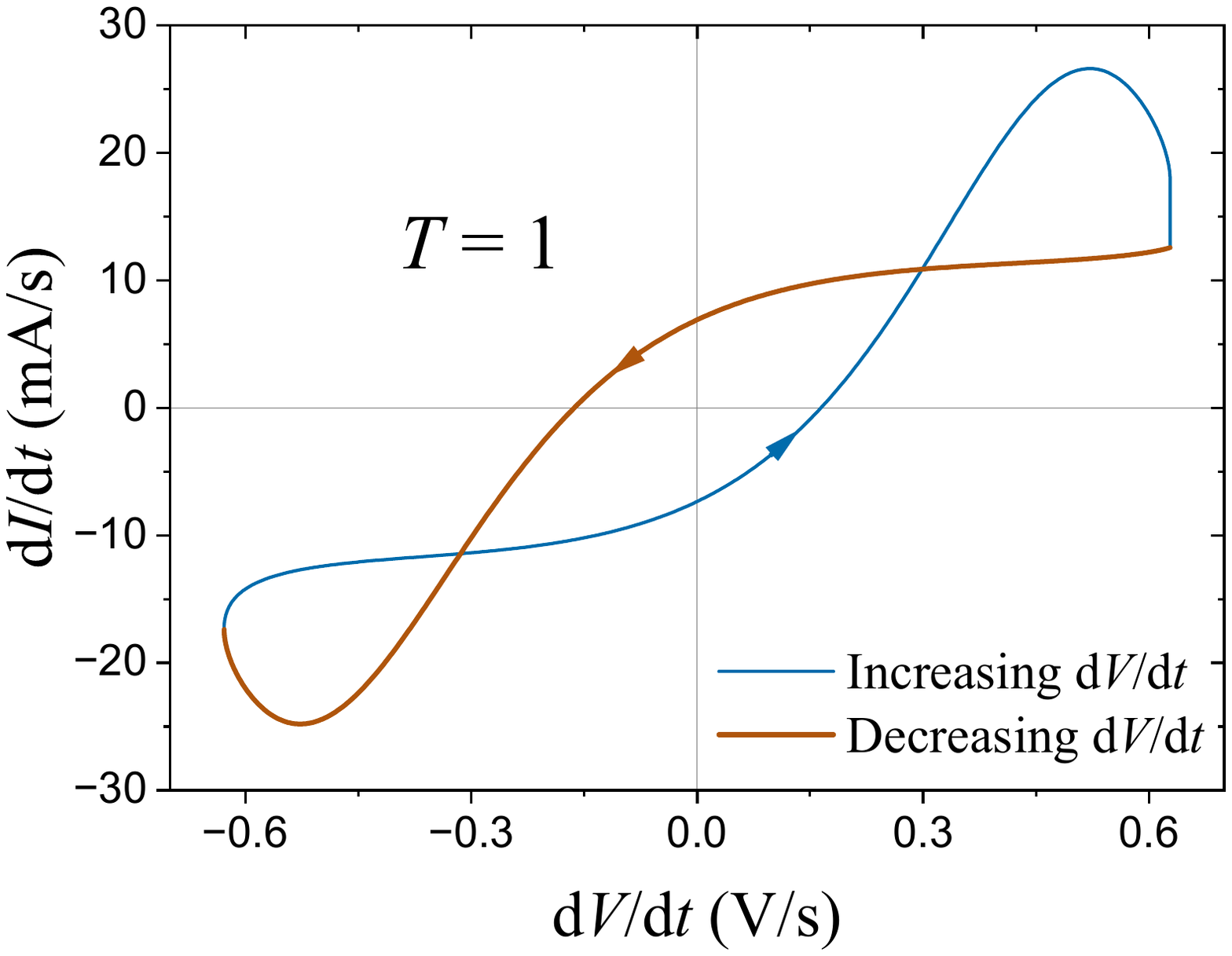} \\
    (b) \includegraphics[width=0.93\linewidth]{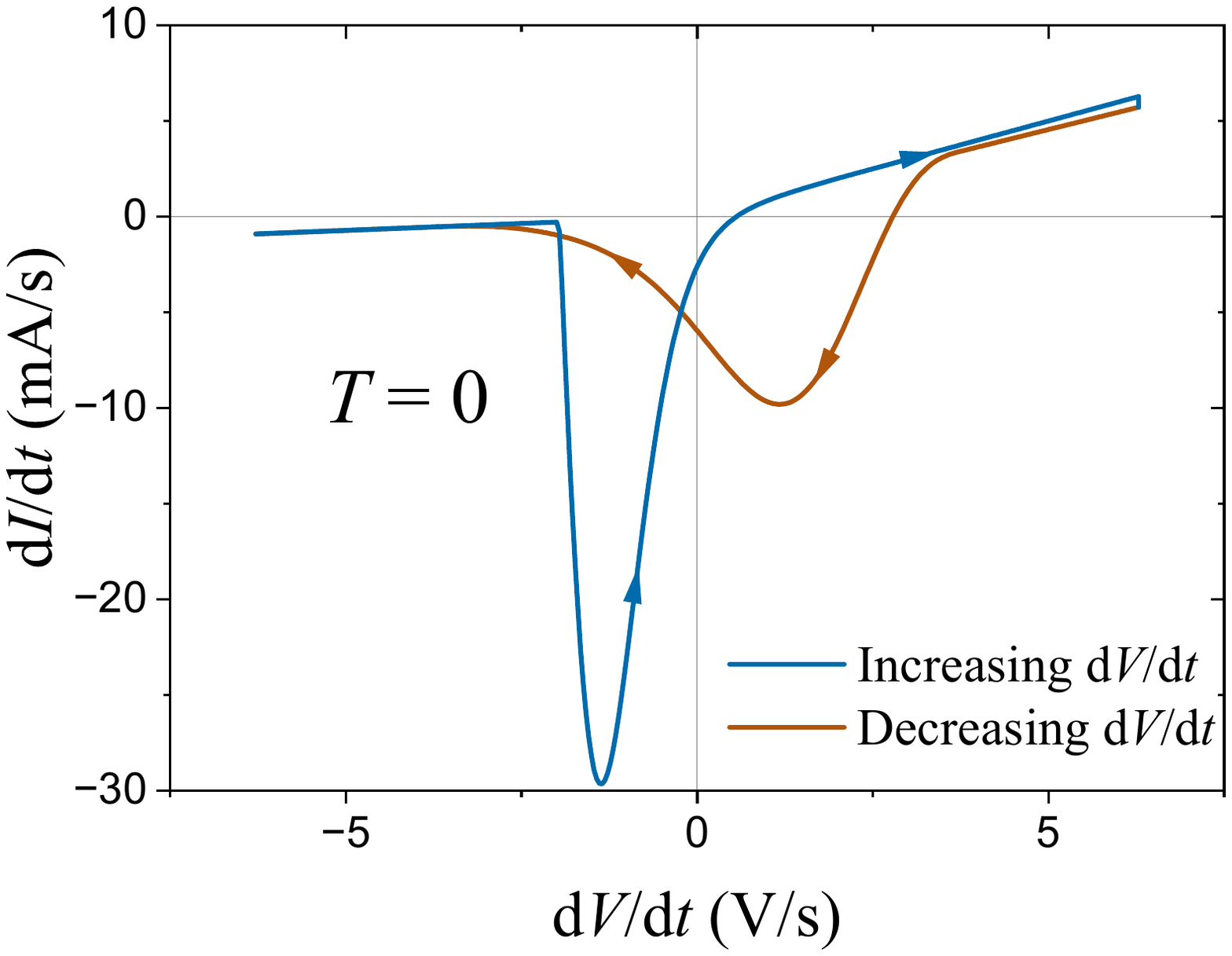} 
    \caption{Examples of \(\dot{\gamma}\) contours corresponding to (a) the thermistor hysteresis curve in Fig.~\ref{fig:2}(a) and (b) the threshold-type hysteresis curve in Fig.~\ref{fig:2}(b). $T$ represents the rotation number of the corresponding hysteresis curve in Fig.~\ref{fig:2}.}
    \label{fig:A1}
\end{figure}

The thermistor memristive equations are given by~\cite{Pershin01042011}
\begin{align*}
    I(t) &= \left[R_0e^{\beta\left(\frac{1}{T(t)}-\frac{1}{T_0}\right)}\right]^{-1}V(t),\\
    C_h\frac{\textnormal{d}x}{\textnormal{d}t}& = \left[R_0e^{\beta\left(\frac{1}{T(t)}-\frac{1}{T_0}\right)} \right]^{-1}V(t)^2+\delta\left(T_{env}-T(t)\right).
\end{align*}
In Fig.~\ref{fig:2}(a) and~\ref{fig:A1}(a), the following parameters were used with a sinusoidal driving voltage, \(V(t) = \textnormal{\textit{v}}_0\textnormal{sin}(2\pi\omega t)\),
\begin{gather*}
    \textnormal{\textit{v}}_0=1\hspace{1mm}\mathrm{ V}, \quad T_0=300\hspace{1mm}\mathrm{ K}, \quad T_{env}=300\hspace{1mm}\mathrm{ K}, \\
    R_0=100\hspace{1mm}\mathrm{ \Omega}, \quad C_h=0.1\hspace{1mm}\mathrm{ \hspace{1mm}\frac{\mathrm{J}}{\mathrm{K}}}, \quad \delta=0.1\mathrm{ \frac{\textnormal{J}}{\mathrm{s\cdot K}}}, \\ \beta = 5\cdot10^5\hspace{1mm}\mathrm{ K}, \quad \omega=0.1\hspace{1mm}\mathrm{ Hz}. 
\end{gather*}

The threshold-type memristive equations are~\cite{Kvatinsky2013}
\begin{gather*}
    I(t) = G_M(x)V(t), \\
    \frac{\textnormal{d}x}{\textnormal{d}t}=\begin{cases}
        k_{off}\left(\frac{V}{\textnormal{\textit{v}}_{+}}-1\right)^{\alpha_{off}}f_{off}(x) &\text{, \(0<\textnormal{\textit{v}}_{+}<V,\)}\; \\
        0 &\text{, \(\textnormal{\textit{v}}_{-}<V<\textnormal{\textit{v}}_{+}\),}\; \\
        k_{on}\left(\frac{V}{\textnormal{\textit{v}}_{-}}-1\right)^{\alpha_{on}}f_{on}(x) &\text{, \(V<\textnormal{\textit{v}}_{-}<0\),}
    \end{cases} \\
    G_M(x) = G_{max}+\left(G_{min}-G_{max}\right)x, \\
    f_{off}(x) = 1-x, \\
    f_{on}(x) = x. 
\end{gather*}
This device model is simulated using a sinusoidal driving voltage, \(V(t) = \textnormal{\textit{v}}_0\textnormal{sin}(2\pi\omega t).\)
The parameters used for the simulations in Fig.~\ref{fig:2}(b) and~\ref{fig:A1}(b) are 
\begin{gather*}
    \textnormal{\textit{v}}_{+}=0.8\hspace{1mm}\mathrm{V}, \quad \textnormal{\textit{v}}_{-}=-0.95\hspace{1mm}\mathrm{V}, \quad \textnormal{\textit{v}}_0=1\hspace{1mm}\mathrm{ V}, \\
    \omega=1\hspace{1mm}\mathrm{ Hz}, \quad \alpha_{off} = 3, \quad \alpha_{on}=1, \\
    k_{off}=2\cdot10^3, \quad k_{on}=-2\cdot10^3, \\
    G_{max}=10^{-3}\hspace{1mm}\mathrm{\Omega^{-1}}, \quad G_{min}=10^{-4}\hspace{1mm}\mathrm{\Omega^{-1}}. 
\end{gather*}
In Fig.~\ref{fig:5}(b), the bottom curve is generated using different voltage threshold values:
\begin{gather*}
    \textnormal{\textit{v}}_{+}=0\hspace{1mm}\mathrm{V} \quad \textnormal{and} \quad \textnormal{\textit{v}}_{-}=-0.65\hspace{1mm}\mathrm{V}.
\end{gather*}

Using the selected parameters, the above models are simulated to generate the hysteresis curves shown in Fig.~\ref{fig:2}(a),~\ref{fig:2}(b) and~\ref{fig:5}(b). The corresponding \(\dot{\gamma}\) contours are then obtained by numerically approximating the time derivative of \(\gamma\).

{\it Appendix B: Rotation and winding numbers---}Let us consider a memory circuit element specified by general Eqs.~(\ref{eq:01}) and (\ref{eq:02}). For convenience and mathematical clarity, we introduce dimensionless input and output variables
\begin{equation}
u(t)\equiv \frac{U(t)}{U_0}, \quad y(t)\equiv \frac{Y(t)}{Y_0},
\end{equation}
where $U_0$ and $Y_0$ are normalization constants with units of corresponding input and output circuit variables, respectively, and $t\in [0,\mathscr{T})$, where $\mathscr{T}$ is the period.

The rotation (or turning) number of a 2D closed curve is the total number of full rotations its tangent vector completes during one full trip around the loop. Mathematically, it can be evaluated using a well-known expression~\cite{carmo_differential_1976}
\begin{equation}
    T=\frac{1}{2\pi}\int\limits_0^\mathscr{T}\frac{\dot{u}(t)\ddot{y}(t)-\dot{y}(t)\ddot{u}(t)}{\left(\dot{u}(t)\right)^2+\left(\dot{y}(t)\right)^2}\textnormal{d}t,
\end{equation}
where dots represent time derivatives. Additionally, the rotation number can be divided into distinct contributions from the first and second half-periods.
Alternatively,
\begin{equation}
    T=\frac{1}{2\pi}\oint_C \textnormal{d}\theta,
\end{equation}
where $\theta$ is the direction of the tangent vector.

The winding number counts how many full, counterclockwise loops a closed curve makes around a chosen reference point $(u_r,y_r)$. It can be evaluated according to the well-known expression~\cite{banchoff_differential_2016}
\begin{equation}
    W=\frac{1}{2\pi}\int\limits_0^\mathscr{T}\frac{\left(u(t)-u_r\right)\dot{y}(t)-\left(y(t)-y_r\right)\dot{u}(t)}{\left(u(t)-u_r\right)^2+\left(y(t)-y_r\right)^2}\textnormal{d}t.
\end{equation}
Additionally, the topological study of memelements curves requires locating their crossing and self-tangency points. For $t_k,\tau\in [0,\mathscr{T})$ with $t_k< \tau$, these special points are defined by 
\begin{equation} 
u(t_k)=u(\tau), \quad y(t_k)=y(\tau) .
\end{equation}
Self-tangency points are defined by an additional derivative condition
\begin{equation}
    \dot{u}(t_k)=-\dot{u}(\tau), \quad \dot{y}(t_k) = -\dot{y}(\tau)
\end{equation}

For memristive devices, under typical experimental conditions, one such point is $(0,0)$.

The preceding integral expressions for the rotation and winding numbers can be cumbersome to evaluate analytically. A more convenient approach is to express them as contour integrals by introducing a complex input-output representation
\begin{equation}
    z(t) = u(t) +iy(t).
\end{equation}
Additionally, a parametrized curve can be defined as
\begin{equation}
    \gamma=[u(t),y(t)]
\end{equation}
from which it follows \(\dot{\gamma}=[\dot{u}(t),\dot{y}(t)]. \)

Under this redefinition, the rotation and winding numbers can be evaluated through the following expressions
\begin{equation}\label{eq:12}
    T = \frac{1}{2\pi i }\oint_{\dot{\gamma}}\frac{\textnormal{d}{w}}{{w}}
\;\;\;\textnormal{and}\;\;\;
    W = \frac{1}{2\pi i}\oint_\gamma \frac{\textnormal{d}z}{z-z_r}
\end{equation}
where \(w = \dot{z}\) and \(z_r = u_r+iy_r\). At this point, it is also necessary to require \(\gamma\) to be a regular closed curve such that \(z_r \notin \gamma\) and \((0,0)\notin \dot{\gamma}\).

{ \it Appendix C: Prescription for Experimental Data---}As seen in Figs.~\ref{fig:2}(c) and (d), experimental hysteresis curves frequently exhibit singular points, such as cusps. Consequently, these curves must be characterized using winding numbers and physics-protected self-tangencies rather than Whitney-Arnold invariants. A key challenge in this classification is consistently identifying and tracking individual loops throughout deformations to distinguish genuine topological changes. This is further complicated by fluctuations in the measured response arising from noise and variations in experimental conditions, which can introduce additional crossings or self-tangencies. However, such features may also arise from the intrinsic device dynamics. To distinguish significant hysteretic regions associated with device behavior from those potentially induced by experimental fluctuations, we propose a procedure that focuses the analysis on regions of significant hysteresis. Specifically, we define a minimum width along the driving variable and a minimum separation between the forward and reverse branches in the non-driving variable. These thresholds are chosen to be several orders of magnitude smaller than the driving amplitude and characteristic scale of the device response, respectively. Loops exceeding both thresholds are identified as significant hysteresis regions and are expected to be robust against sufficiently small deformations. Consequently, minor noise-induced fluctuations or variations in measurement conditions should have limited influence on their characterization. As expected, this procedure emphasizes larger hysteretic features and may therefore overlook subtle contributions arising from the intrinsic device dynamics.

This procedure is applied to the classification of the hysteresis curves in Figs.~\ref{fig:2}(c) and (d), as presented in Tab.~\ref{tab:1}, rather than accounting for small loops arising from noise or measurement uncertainty. However, the reliability of the classification depends on distinguishing noise-induced features from those arising from intrinsic device dynamics. Measurement uncertainty should therefore be minimized wherever possible to reduce ambiguity in the resulting topological characterization.

\bibliography{Xbibli}

\end{document}